\documentclass[trackchanges,twocolumn,twocolappendix]{aastex701}
\usepackage{siunitx}  
\usepackage{booktabs} 
\usepackage{multirow} 
\usepackage{bm}       
\usepackage{enumitem}
\usepackage{graphicx}
\usepackage{lipsum}
\usepackage{amsmath}
\usepackage{amssymb}
\usepackage{subcaption}
\usepackage{xcolor}

\begin{document}

\title{The dual role of early environments: Physical mechanisms of enhancing and suppressing star formation in low-mass galaxies at cosmic noon}

\author[orcid=0009-0009-6737-5943,gname='Hayate',sname='Hagiwara']{Hayate Hagiwara}
\affiliation{Astronomical Institute, Tohoku University, 6-3 Aramaki, Aoba-ku, Sendai 980-8578, Japan}
\email[show]{hayate.hagiwara@astr.tohoku.ac.jp}  

\author[orcid=0000-0002-2993-1576,gname='Tadayuki',sname='Kodama']{Tadayuki Kodama}
\affiliation{Astronomical Institute, Tohoku University, 6-3 Aramaki, Aoba-ku, Sendai 980-8578, Japan}
\email{kodama@astr.tohoku.ac.jp}

\author[orcid=0000-0002-1319-3433,gname='Hidenobu',sname='Yajima']{Hidenobu Yajima}
\affiliation{Center for Computational Sciences, University of Tsukuba, 1-1-1 Tennodai, Tsukuba, Ibaraki 305-8577, Japan}
\email{yajima@ccs.tsukuba.ac.jp}

\author[orcid=0000-0002-9509-2774,gname='Kazuki',sname='Daikuhara']{Kazuki Daikuhara}
\affiliation{Institute of Space and Astronautical Science, Japan Aerospace Exploration Agency, 3-1-1, Yoshinodai, Chuou-ku, Sagamihara, Kanagawa 252-5210, Japan}
\email{daikuhara@ir.isas.jaxa.jp}


\begin{abstract}
Low-mass galaxies are optimal tracers to probe environmental impacts on galaxy evolution.
However, wide and deep observational studies at $z\sim 2$ are still limited due to their faintness thus physical interpretations are still lacking and hard to verify from observations alone. 
Therefore, we analyze the IllustrisTNG simulation to verify environmental effects on star formation activity at $z=2$, and identify the physical mechanisms behind them.
We classify galaxies based on stellar mass, star formation activities and environment using the same indicators in the observational studies.
We find a clear trend that the number ratios of both starburst and quenching galaxies to normal star-forming galaxies significantly increase towards higher-density environment.
For low-mass ($10^8 < M_*/\mathrm{M_\odot} < 10^{9}$) starbursts, primary environmental drivers are efficient gas infall and temporary gas compression induced by ram pressure, whereas merger-driven starbursts are less important as they decline in dense environment.
Furthermore, ram pressure stripping is also responsible for low-mass galaxy quenching in high-density environment.
We provide the first theoretical clues to early environmental effects at cosmic noon in comparison with observations.
\end{abstract}

\keywords{\uat{Galaxy environments}{2029} --- \uat{Galaxy evolution}{594} --- \uat{Starburst galaxies}{1570} --- \uat{Galaxy quenching}{2040}}
\section{Introduction} 
\label{sec:Introduction}
The universe is very inhomogeneous in matter distributions on large scales, characterized by the cosmic web of filaments, sheets, voids (underdense regions), and dense clusters at the nodes of filaments in the other extremes.
Such large-scale structures exert a significant influence on galaxy evolution. Environments are known to play critical roles in the supply of cold gas \citep{Dekel_2006_MNRAS, Dekel_2009_Nature}, regulation of star formation activity \citep{Kauffmann_2004_MNRAS, Wetzel_2013_MNRAS}, morphological transformation \citep{Dressler_1980_ApJ, Bamford_2009_MNRAS}, and eventually the quenching of galaxies \citep{Lewis_2002_MNRAS, Peng_2010_ApJ, Cortese_2021_PublAstronSocAust}. 
Proto-clusters, as the progenitors of present-day virialized clusters, serve as particularly important laboratories at high redshifts where we see the onset of various environmental effects (see \cite{Overzier_2016_AandARev} and \cite{Alberts_2022_Universe} for a review), prior to the establishment of hot, shock-heated intra-cluster medium in the deep potential wells.

In the local Universe, the environmental dependence of star formation activity is well established. 
Wide-field spectroscopic surveys have shown that both the fraction of star-forming galaxies and the average specific star formation rate decrease monotonically with increasing local density, largely independent of the dependence on stellar mass  \citep{Peng_2010_ApJ}. 
This trend is commonly attributed to various environment-specific physical processes that act preferentially on galaxies residing in dense regions, including galaxy-galaxy interactions \citep{Moore_1996_Nature} and mergers, which can trigger a nuclear starburst followed by rapid gas consumption \citep{Mihos_1996_ApJ} and subsequent quenching  \citep{DiMatteo_2005_Nature}, ram-pressure stripping (RPS, \cite{Gunn_1972_ApJ}, see \cite{Boselli_2022_AandARev} for a review) of the interstellar medium as galaxies traverse a hot intra-cluster medium, and strangulation \citep{Larson_1980_ApJ, Peng_2015_Nature}, whereby the supply of fresh gas from the circum-galactic medium is truncated, leading to the gradual decline of star formation activities \citep{Gomez_2003_ApJ}. 
In this local picture, dense environments act predominantly to suppress star formation activity.

Recent observations at higher redshifts, however, present a markedly different picture. 
Deep narrow-band imaging surveys of proto-clusters at $z\sim2$ extend the accessible stellar-mass range down to low-mass galaxies ($10^8 < M_*/\mathrm{M_\odot} < 10^{9}$), and report that such galaxies lie systematically above the star-forming main sequence defined by the coeval field population \citep{Hayashi_2016_ApJL, Daikuhara_2024_MNRAS, Daikuhara_2026_MNRAs}.
This result stands in contrast to the trend observed in the local Universe: rather than suppressing star formation, extremely dense environments at $z\sim2$ appear to enhance star formation activity, at least among low-mass galaxies.
However, studies investigating the relationship between galaxy environment and star formation activity across the redshift range including $z \sim 2$ (e.g., \cite{Scoville_2013_ApJ, Darvish_2016_ApJ, Chartab_2020_ApJ, Taamoli_2024_ApJ, Shi_2024_ApJ, Hatamnia_2026_ApJ}) have yet to yield a unified picture of how environment correlates with star formation activity at this epoch.
Notably, most of these surveys are restricted to stellar masses above $10^9\,\mathrm{M_\odot}$, leaving the low-mass regime largely unexplored.
Within this mass range, some studies \citep{Kawinwanichakij_2017_ApJ, Chartab_2020_ApJ} report star-formation suppression in high-density environments, which is often interpreted as a consequence of mass quenching rather than genuine environmental effects.
In contrast, other studies \citep{Darvish_2016_ApJ, Shi_2024_ApJ} find no clear correlation between environment and star formation.

Moreover, even in systems where environmental enhancement is evident, its physical origin remains unclear and needs to be identified.
Candidate mechanisms include galaxy interactions/mergers expected to occur more frequently in overdense regions \citep[e.g.,][]{Lin_2010_ApJ}, which can drive the gas towards galactic centers and trigger bursts of star formation \citep{Hernquist_1989_Nature, Barnes_1991_ApJ, Mihos_1996_ApJ}. 
Another candidate is the enhanced cold gas accretion within the filaments and towards the nodes of filaments in the form of narrow and dense gas streams which efficiently fuel the galaxies embedded in the filaments and the cores, until the infalling gas is eventually shock-heated in the massive developed halos and fully ionized \citep{Dekel_2009_Nature, Nelson_2013_MNRAS}. 
However, the relative contributions of these various physical mechanisms to the observed enhancement of star formation remain largely unconstrained.

Observational data alone cannot disentangle these possibilities. 
Star formation rates and gas-phase properties measured at a single epoch reflect only the instantaneous state of a galaxy and do not directly encode the physical origin or accretion history of the gas being consumed, nor do they permit the relative contributions of individual environmental processes to be quantified. 
Cosmological hydrodynamical simulations offer a complementary approach to this problem, as they follow the full accretion and merger history of individual galaxies, thereby enabling the physical drivers of star formation to be traced and identified directly.

There are two critical questions that have motivated the present study. 
First, do the cosmological simulations reproduce the observationally reported enhancement or suppression of star formation activities in dense environments at $z\sim2$?
Addressing this question is particularly crucial for low-mass galaxies, which are highly sensitive to environmental impacts yet remain poorly constrained observationally due to limited sample sizes and poor completeness.
Second, if environmental modulation of star formation is present, what physical mechanisms drive these trends?
Leveraging the full evolutionary track of each simulated galaxy, we can disentangle the complex interplay between galaxies and surroundings.

In this work, star formation activities and environments in the simulations are defined using the same indicators employed in the corresponding observational studies to secure direct correspondence with the observed trends. 
This framework is then used to identify the physical processes responsible for the environmental dependence of star formation activities at $z\sim2$.

This paper is organized as follows. 
In Section~\ref{sec:Method}, we briefly introduce the publicly available IllustrisTNG simulations and describe our methods to classify galaxies and identify environmental effects in a consistent way with observations.
Section~\ref{sec:Results} presents the fractions of star formation enhanced and suppressed galaxies with respect to the normal star-forming population, along with their environmental origins.
In Section~\ref{sec:Discussion}, we explore the physical drivers of these environmental trends, their time evolution, and implications in the context of recent observational findings.
Our main results are summarized in Section~\ref{sec:Conclusions}.

\section{Method}
\label{sec:Method}
\subsection{Cosmological simulation}
\label{ssec:Cosmological simulation}
In this study, we use TNG100-1 cosmological hydrodynamical simulation of the IllustrisTNG project (hereafter TNG100, see details in \cite{Nelson_2019_CAC, Nelson_2018_MNRAS, Springel_2018_MNRAS, Marinacci_2018_MNRAS, Pillepich_2018b_MNRAS, Naiman_2018_MNRAS}).  
TNG100 follows a periodic cubic volume of $75\,h^{-1}\,\mathrm{cMpc}$ ($110.7\,\mathrm{cMpc}$) on a side with $1820^3$ dark matter particles and $1820^3$ initial gas cells, using the moving-mesh code \textsc{arepo} \citep{Springel_2010_MNRAS}.
The mass resolutions are $7.5 \times 10^6\,\mathrm{M_\odot}$ for dark matter and $1.4 \times 10^6\,\mathrm{M_\odot}$ for baryons.
The galaxy formation model includes radiative gas cooling, star formation, stellar evolution, chemical enrichment, stellar feedback, magnetic fields, and the growth of supermassive black holes with thermal and kinetic feedback \citep{Weinberger_2017_MNRAS, Pillepich_2018a_MNRAS}.
Halos are identified with the friends-of-friends algorithm, and subhalos with \textsc{subfind} \citep{Springel_2001_MNRAS}.

We include all simulated galaxies (\texttt{subhalos} which \texttt{SubhaloFlag==True}) with $M_* > 10^8 \,\mathrm{M_\odot}$ at $z=2.0$ (snapshot$=$33) for this analysis.
Our estimates are based on masses or star formation rates (SFRs) measured within twice the half stellar mass radius (\texttt{InRad}), unless otherwise noted.

\subsection{Classification of galaxies}
\label{ssec:Classification of galaxies}
In this analysis, we classify galaxies based on three different indicators in order to treat the evolution of mass and environment independently; Stellar mass, star formation activity and environment.
\subsubsection{Stellar mass}
\label{sssec:Stellar mass}
We classify galaxies into three bins based on their stellar masses:
\begin{itemize}
    \item low-mass: $10^8 < M_*/\mathrm{M_\odot} < 10^9$
    \item intermediate-mass: $10^9 < M_*/\mathrm{M_\odot} < 10^{10}$
    \item high-mass: $10^{10} < M_*/\mathrm{M_\odot} < 10^{11}$
\end{itemize}
In this paper, we will primarily focus on low-mass galaxies.
However, to account for mass dependence, we also present results for more massive galaxies classified into other mass bins for comparison.
We verified that varying the stellar mass bin definitions slightly (e.g., 0.5 dex) does not significantly affect our main conclusions.

\subsubsection{Star formation activity} \label{sssec:Star formation activity}
Galaxy stellar mass and SFR exhibit a tight relationship over a wide mass range named as the star-forming main sequence (e.g., \cite{Brinchmann_2004_MNRAS, Noeske_2007_ApJ, Elbaz_2007_AandA, Daddi_2007_ApJ}).
Galaxies are classified into four bins based on their deviations from the star-forming main sequence: 
\begin{equation}
    \Delta\mathrm{MS} \equiv \log\left( \frac{\mathrm{SFR}}{\mathrm{SFR}_{\mathrm{MS}}} \right).
\end{equation}
The star formation rate on the main sequence for a given stellar mass ($\mathrm{SFR}_{\mathrm{MS}}(M_*)$) is obtained by performing a linear fit to the stellar mass–-SFR relation for the sample galaxies in each stellar mass bin. 
In order to locate the true spine of the main sequence, we remove the quenching/quenched populations as well as star-bursting populations well below or above the main sequence by applying an iterative $\sigma$-clipping procedure, and we derive a robust estimate of $\mathrm{SFR}_{\mathrm{MS}}$.
The average scatter around the main sequence is approximately $\pm0.3$ dex, regardless of stellar mass.

Based on $\Delta\mathrm{MS}$, galaxies are classified as follows:
\begin{itemize}
    \item SB (Starburst): $\Delta\mathrm{MS} > 0.5$
    \item MS (Main sequence): $-0.5 < \Delta\mathrm{MS} < 0.5$
    \item GV (Green valley): $-1.0 < \Delta\mathrm{MS} < -0.5$
    \item Q (Quiescent): $\Delta\mathrm{MS} < -1.0$
\end{itemize}
Note that the SFR of simulated galaxies has a lower limit due to the mass resolution. 
In TNG100, this threshold is approximately $\log(\mathrm{SFR}/M_{\odot}\,\mathrm{yr}^{-1}) \sim -4$ \citep{Donnari_2019_MNRAS}, and galaxies below this limit are assigned $\mathrm{SFR}=0$. 
In this analysis, we randomly assign values of $\Delta\mathrm{MS}$ between $-4$ and $-5$ to these galaxies for convenience.

\begin{figure}
    \centering
    \includegraphics[width=0.9\linewidth]{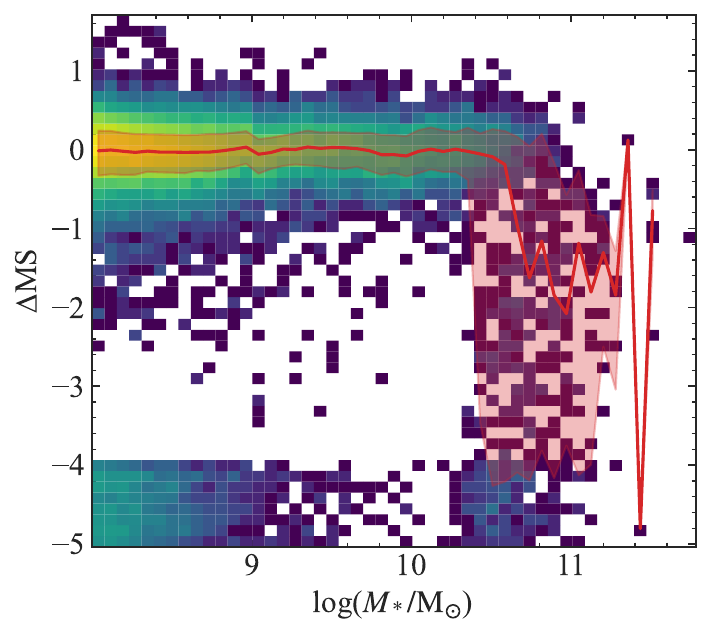}
    \caption{
    The deviations from the main sequence ($\Delta\mathrm{MS}$) of the simulated galaxies are shown as a function of stellar mass. 
    Colors show the logarithmic frequency in each bin. 
    The red line indicates the median $\Delta\mathrm{MS}$ within each stellar mass bin, while the shaded areas mark the 16th--84th percentile intervals.
    }
    \label{fig:MS}
\end{figure}

Figure~\ref{fig:MS} shows the $\Delta\mathrm{MS}$--stellar mass relation of the simulated galaxies.
As indicated by the shaded areas (the 16th--84th percentile intervals), the typical dispersion in $\Delta\mathrm{MS}$ remains constant at roughly $\pm 0.3\,\mathrm{dex}$, independent on stellar mass. 
Visually, the figure shows a larger scatter at lower masses due to extended tails, likely because they have a smaller number of star-forming sites within each galaxy and thus a star formation rate in a single region can significantly impact the overall star formation rate of the entire galaxy (see \cite{Kruijssen_2014_MNRAS, Matthee_2019_MNRAS}).
The sharp decrease in $\Delta\mathrm{MS}$ at $M_* > 10^{10.5}\,\mathrm{M_\odot}$ is attributed to the transition of the AGN feedback from the thermal (quasar) mode to the kinetic mode \citep{Weinberger_2018_MNRAS}.
Furthermore, a substantial amount of quenched galaxies with $M_* < 10^{9}\,\mathrm{M_\odot}$ is thought to result from environmental stripping \citep{Donnari_2020_MNRAS}.

\subsubsection{Environment}
\label{sssec:Environment}
Galaxies are classified into four bins based on their local densities. 
Following previous studies (e.g., \cite{Dressler_1980_ApJ, Balogh_2004_MNRAS, Muldrew_2012_MNRAS, Goubert_2024_MNRAS}), the local density is characterized by the overdensity $1+\delta_n$, defined as
\begin{equation}
    1+\delta_n = \frac{n / (\frac{4}{3}\pi d_n^3)}{N_{\mathrm{tot}} / L_{\mathrm{box}}^3},
\end{equation}
where $d_n$ is the three-dimensional distance to the $n$-th nearest neighbor with $M_* > M_{\mathrm{thre}}$, $N_{\mathrm{tot}}$ is the total number of galaxies, and $L_{\mathrm{box}}^3$ is volume of the simulation box. 
In this analysis, we adopt $n=5$ and $M_{\mathrm{thre}} = 10^9 \, \mathrm{M_\odot}$, as this choice produces the tightest and most linear correlation between $\log(1+\delta_n)$ and halo mass. 
We confirm that varying these parameters by a factor of several does not qualitatively change our main results.
The environments are classified using the median $m=-0.02$ and standard deviation $\sigma=0.88$ of $\log(1+\delta_5)$ as follows:
\begin{itemize}
    \item low density, denoted ``low'':\\ $\log(1+\delta_5) < m-\sigma$
    \item middle density, denoted ``mid'': \\$m-\sigma < \log(1+\delta_5) < m+\sigma$
    \item high density, denoted ``high'': \\$m+\sigma < \log(1+\delta_5) < m+2\sigma$
    \item extra high density, denoted ``ex-high'':\\ $\log(1+\delta_5) > m+2\sigma$
\end{itemize}

\begin{figure*}
    \centering
    \includegraphics[width=0.85\textwidth]{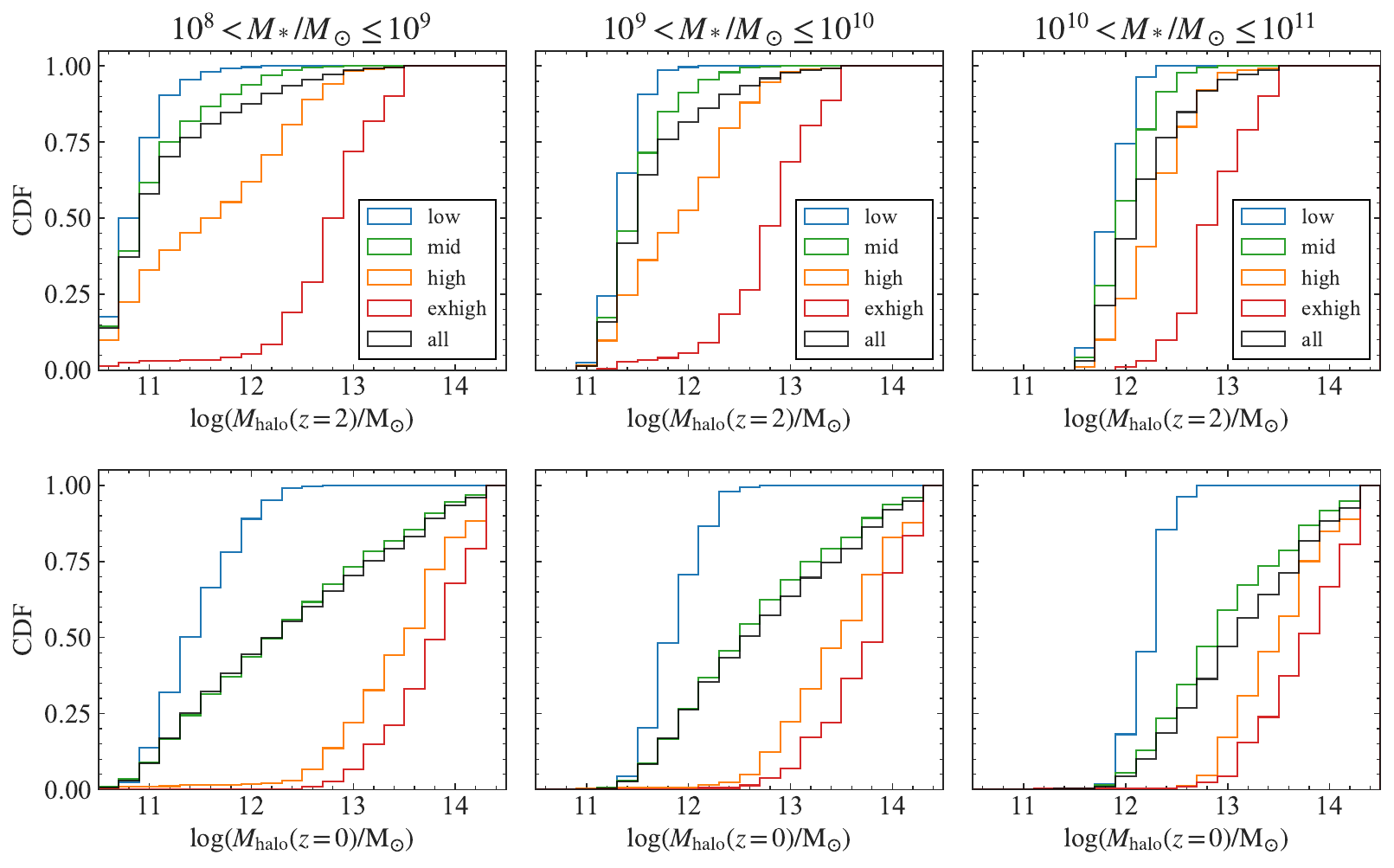}
    \caption{
    The cumulative distribution function of the host halo masses for galaxies classified by each environment at $z=2$ (upper panels) and their descendants at $z=0$ (lower panels). Blue, green, orange, red lines correspond to low, mid, high, ex-high environments, respectively, and the black line represents the whole galaxies in each stellar mass bin.
    }
    \label{fig:env-halo}
\end{figure*}

Figure~\ref{fig:env-halo} shows the cumulative distribution function of the host halo masses for galaxies classified in each environmental bin. 
Blue, green, orange, and red lines correspond to ``low'', ``mid'', ``high'', and ``ex-high'' environments, respectively, and black line represents the whole galaxies in each stellar mass bin.
The upper panels display the results at $z=2$, while the lower panels show their descendants at $z=0$.
The mass of the host halo for galaxies in the low environment scales with the stellar mass of the galaxies because the majority of them in the low environment are isolated central galaxies.
On the other hand, the host halo masses for galaxies in the ex-high environment do not simply scale with their stellar mass, with the most falling within the range of $10^{12} < M_\mathrm{halo}/\mathrm{M_\odot} < 10^{13.5}$.
This is because, in the ex-high environment, many of the galaxies have been accreted into more massive host halos as satellite galaxies.
The overall host halo mass distribution for the full sample in a given mass bin (black line) shifts toward higher values with increasing stellar mass.
This reflects the tendency that more massive galaxies tend to reside in more massive halos or higher-density regions.

The mass distribution of the descendant halos at $z=0$, predicted from the host halos at $z=2$, shows little change in the low environment.
In contrast, in the ex-high environment, the descendant halos have grown significantly to approximately $10^{13} < M_\mathrm{halo}/\mathrm{M_\odot} < 10^{14}$, consisting primarily of the most massive halos present in the TNG100 simulation.
This demonstrates that the local galaxy density defined by the $n$th-nearest neighbors can robustly identify the regions which are destined to evolve into galaxy clusters by the present-day.

Table~\ref{tab:galaxy_sample} lists the numbers of galaxies in each sub-population classified by stellar mass, environment and star formation activity.
The numbers of galaxies in each mass bin are 32528, 8171, and 2381 for the low-, intermediate-, and high-mass categories, respectively.

\begin{table}[htbp]
\centering
\caption{Number of galaxies in each sub-population classified by mass, environment and star formation activity at $z=2$.}
\label{tab:galaxy_sample}
\centering
\hspace*{-17mm}
\begin{tabular}{lrrrrr}
\toprule
Environment & Total & SB & MS & GV & Q\\
\midrule
\multicolumn{6}{l}{\textbf{Low-mass} ($10^8 < M_*/\mathrm{M_\odot} < 10^9$)} \\
\hline
    low  & 3338 & 41 & 3248 & 44 & 5 \\
    mid  & 24168 & 349 & 22783 & 587 & 449 \\
    high  & 3364 & 74 & 2585 & 235 & 470 \\
    exhigh  & 1658 & 52 & 727 & 137 & 742 \\
\midrule
\multicolumn{6}{l}{\textbf{Intermediate-mass} ($10^9 < M_*/\mathrm{M_\odot} < 10^{10}$)} \\
\hline
    low  & 569 & 2 & 560 & 7 & 0 \\
    mid  & 5992 & 89 & 5781 & 105 & 17 \\
    high  & 1043 & 22 & 923 & 62 & 36 \\
    exhigh  & 567 & 20 & 377 & 60 & 110 \\
\midrule
\multicolumn{6}{l}{\textbf{High-mass} ($10^{10} < M_*/\mathrm{M_\odot} < 10^{11}$)} \\
\hline
    low  & 46 & 0 & 40 & 3 & 3 \\
    mid  & 1492 & 26 & 1195 & 43 & 228 \\
    high  & 495 & 6 & 370 & 29 & 90 \\
    exhigh  & 348 & 16 & 209 & 23 & 100 \\
\bottomrule
\end{tabular}
\end{table}

\subsection{Environmental effects}
\label{ssec:Environmental effects}
To investigate the physical causes of the enhancement and suppression of star formation activities, we trace the time evolution of galaxies using merger trees in the simulation.
In this analysis, we utilize the \textsc{sublink} \citep{Rodriguez-Gomez_2015_arXivastro-phGA}.
We consider the following three external effects that can influence and regulate the star forming activities in galaxies. We classify galaxies under the influence of each effect.
At $z \sim 2$, the time resolution between adjacent snapshots is approximately $150\,\mathrm{Myr}$.

\subsubsection{Major mergers}
\label{sssec:Major mergers}
Galaxy mergers induce strong non-axisymmetric gravitational potentials that generate tidal torques, causing the cold gas to lose angular momentum and rapidly drain into the central region to trigger a starburst (see \cite{Patton_2020_MNRAS, Hani_2020_MNRAS} for the results in TNG simulation).

We identify major mergers as those with a mass ratio of 1:4 or greater and occurring within one time step at $z=2$.
The time since the last major merger is obtained from the catalog based on the work of \cite{Rodriguez-Gomez_2017_MNRAS} and \cite{Eisert_2022_MNRAS}, where the evolution of a galaxy is traced by identifying its particles in subsequent snapshots.
We note that we first identify major mergers, and then we classify other environmental effects after excluding them in order to avoid numerical fluctuations/discontinuities in the change of physical properties.

\subsubsection{Gas flows}
\label{sssec:Gas flows}
Cold gas accretion to galactic--cluster scale halos is theoretically predicted by \cite{Dekel_2009_Nature}, and it supplies cold gas from the surrounding filaments to intergalactic and to circum-galactic media and into galaxies, enriching the gas contents of the galaxies. 
Consequently, galaxies in dense environments can trigger or sustain their active star formation driven by the abundant supply of external gas \citep[e.g.,][]{Kotecha_2022_MNRAS}. 

To quantify this gas exchange between galaxies and their surrounding regions, we evaluate the average baryon mass accretion rate, $\langle \dot{M}_{\mathrm{bar}} \rangle$, derived from a linear fit of the total baryon mass ($M_{\mathrm{bar}} = M_* + M_{\mathrm{gas}}$) across three consecutive snapshots down to $z=2$. 
Because internal star-formation processes conserve the total baryon mass, the variation in $M_{\mathrm{bar}}$ serves as a direct tracer of net gas inflow or outflow. 
Specifically, we classify galaxies with high fractional accretion rates ($\langle \dot{M}_{\mathrm{bar}} \rangle / M_{\mathrm{bar}} > 1\,[\mathrm{Gyr}^{-1}]$) as ``inflow-dominant'' galaxies. 
Conversely, to isolate systems dominated by strong gas outflows that can directly lead to quenching, we categorize galaxies with $\langle \dot{M}_{\mathrm{bar}} \rangle / M_{\mathrm{bar}} < -1\,[\mathrm{Gyr}^{-1}]$ as ``outflow-dominant'' galaxies.
A threshold of $\langle \dot{M}_{\mathrm{bar}} \rangle / M_{\mathrm{bar}} = \pm 1$ roughly corresponds to the $\pm 1\sigma$ scatter of the distribution. 
This definition allows us to identify galaxy samples that are relatively inflow- or outflow-dominated.

\subsubsection{Ram pressure}
\label{sssec:Ram Pressure}
The ram pressure (RP) is caused by moving through a static intra-cluster medium (ICM), and is given by $P_{\mathrm{ram}} = \rho_{\mathrm{ICM}} v^2$.
Here, $\rho_{\mathrm{ICM}}$ represents the gas density of the ICM, and $v = |\bm{v}_{\mathrm{gal}} - \bm{v}_{\mathrm{halo}}|$ is the relative velocity between a given galaxy and its host halo.
The center of the halo is defined as the center of total mass dominated by dark matter.
To compute the strength of ram pressure acting on each galaxy, we first assume that the density profile of the ICM within the cluster halo is proportional to $r^{-2}$ (see Appendix~\ref{appendixA} for justification).
Given that the total mass of the ICM within the cluster halo is $M_{\mathrm{gas}}^{\mathrm{(halo)}}$, the density is expressed as:
\begin{equation}
  \rho_{\mathrm{ICM}} = \frac{M_{\mathrm{gas}}^{\mathrm{(halo)}}}{4\pi R_{\mathrm{200c}} r^2}. \label{eq:ICM}
\end{equation}
Here, $r = |\bm{r}_{\mathrm{gal}} - \bm{r}_{\mathrm{halo}}|$ is the relative distance between a given galaxy and its host halo.
Furthermore, to evaluate the effectiveness of ram pressure acting on a galaxy, we compute the gravitational restoring pressure $P_{\mathrm{restore}}$ following \cite{McCarthy_2008_MNRAS}:
\begin{equation}
  P_{\mathrm{restore}} = \alpha \frac{G M_{\mathrm{tot}}}{R_{\mathrm{gal}}}\frac{M_{\mathrm{gas}}}{\frac{4}{3}\pi R_{\mathrm{gal}}^3}.
\end{equation}
Here, $G$ is the gravitational constant, $M_{\mathrm{tot}} = M_* + M_{\mathrm{gas}} + M_{\mathrm{DM}}$, and $R_{\mathrm{gal}}$ is defined as twice the half stellar-mass radius. 
We adopt $\alpha = 2$, consistent with the value introduced by \cite{McCarthy_2008_MNRAS}. 
Consequently, galaxies satisfying $\log(P_{\mathrm{ram}}/P_{\mathrm{restore}}) > -0.5$ and located within $R_{\mathrm{200c}}$ at $z=2$ are identified as those subject to effective ram pressure stripping.
We set these criteria to select galaxies where the ram pressure is strong enough to strip their gas reservoirs at the galactic radius.

\begin{figure}[t]
  \centering

  \begin{subfigure}{0.32\linewidth}
    \includegraphics[width=\linewidth]{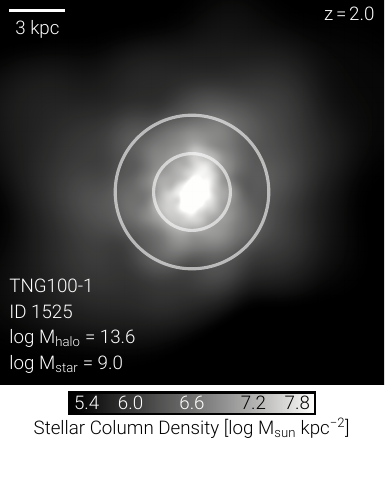}
  \end{subfigure}
  \hfill
  \begin{subfigure}{0.32\linewidth}
    \includegraphics[width=\linewidth]{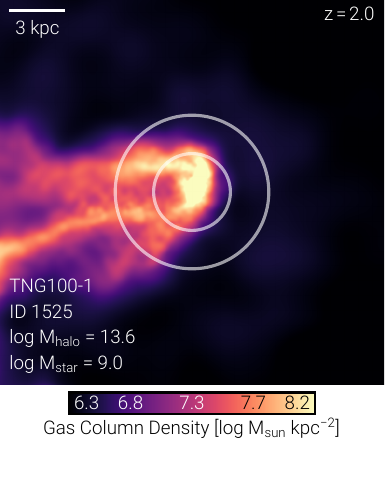}
  \end{subfigure}
  \hfill
  \begin{subfigure}{0.32\linewidth}
    \includegraphics[width=\linewidth]{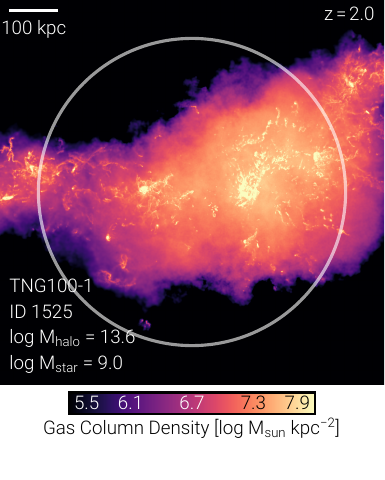}
  \end{subfigure}
  
  \begin{subfigure}{0.32\linewidth}
    \includegraphics[width=\linewidth]{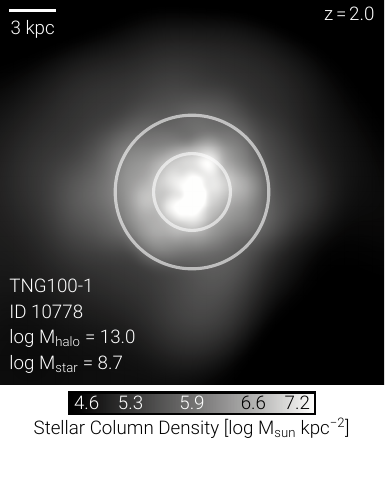}
  \end{subfigure}
  \hfill
  \begin{subfigure}{0.32\linewidth}
    \includegraphics[width=\linewidth]{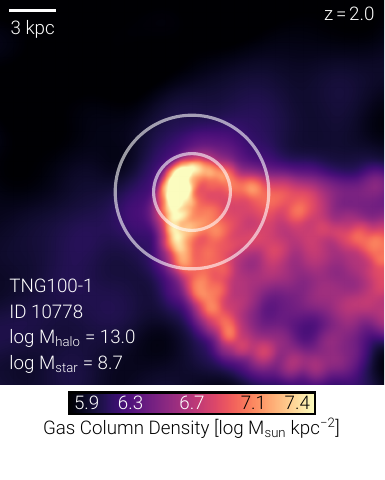}
  \end{subfigure}
  \hfill
  \begin{subfigure}{0.32\linewidth}
    \includegraphics[width=\linewidth]{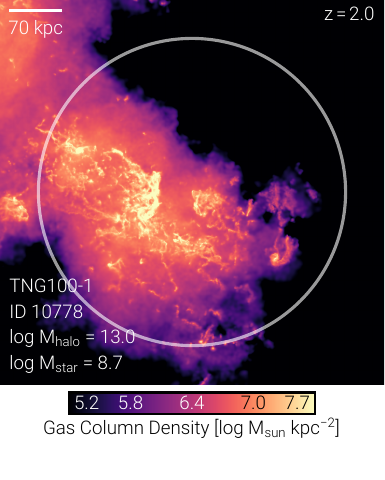}
  \end{subfigure}

  \begin{subfigure}{0.32\linewidth}
    \includegraphics[width=\linewidth]{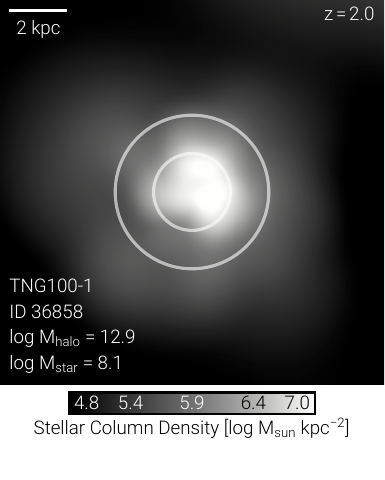}
  \end{subfigure}
  \hfill
  \begin{subfigure}{0.32\linewidth}
    \includegraphics[width=\linewidth]{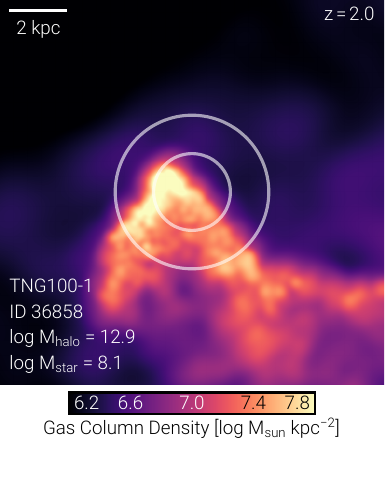}
  \end{subfigure}
  \hfill
  \begin{subfigure}{0.32\linewidth}
    \includegraphics[width=\linewidth]{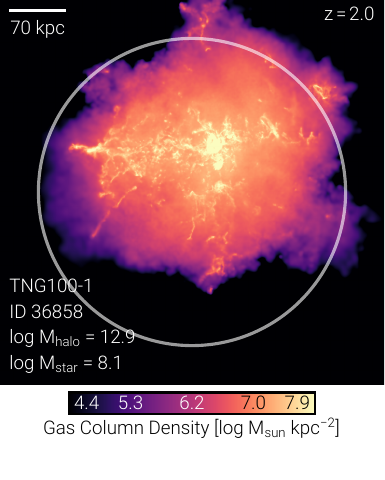}
  \end{subfigure}
  
  \begin{subfigure}{0.32\linewidth}
    \includegraphics[width=\linewidth]{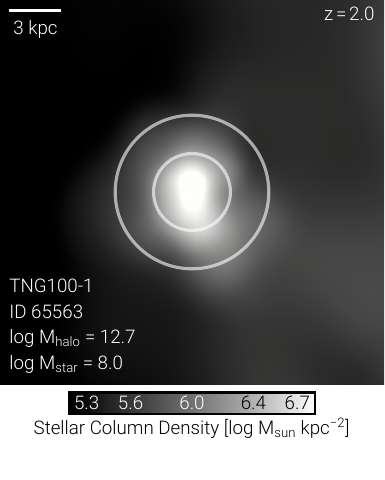}
  \end{subfigure}
  \hfill
  \begin{subfigure}{0.32\linewidth}
    \includegraphics[width=\linewidth]{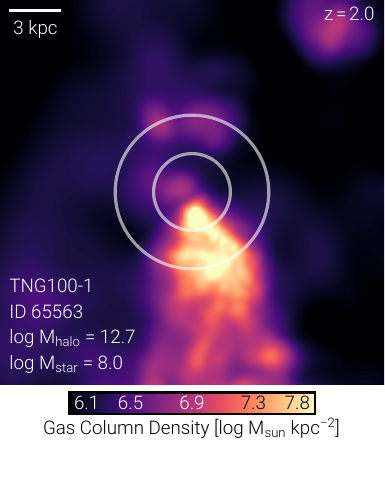}
  \end{subfigure}
  \hfill
  \begin{subfigure}{0.32\linewidth}
    \includegraphics[width=\linewidth]{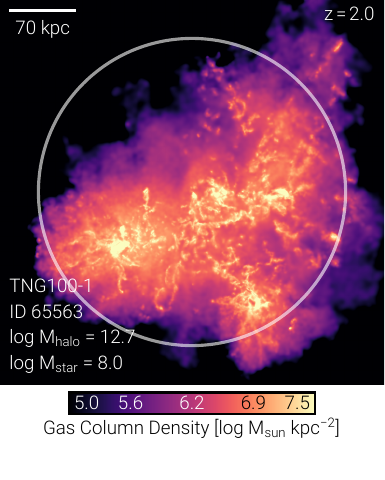}
  \end{subfigure}

  \caption{
  Four examples of RPS galaxies identified by our selection criteria. 
  The left and middle columns show the stellar and gas column densities of each galaxy, respectively, where the inner and outer circles indicate $r_{*, 1/2}$ and $2r_{*, 1/2}$. 
  The right column displays the large-scale gas column density of the host halo. 
  The circle denotes $R_{\mathrm{200c}}$ centered on the galaxy itself rather than the halo center.
  }
  \label{fig:vis_RPS}
\end{figure}

We confirm by visual inspection that our selection successfully identifies ram-pressure–affected galaxies whose stellar and gas components show different morphologies.
Figure~\ref{fig:vis_RPS} illustrates four such ram-pressure-affected galaxies, displaying the spatial distributions of their stellar and gas components alongside the large-scale gas column density of their host halos. 
While the stellar component remains centrally concentrated, the gas distributions are severely disturbed and exhibit characteristic single-tailed morphologies. 
Such offsets in gas--star distributions suggest that these galaxies are predominantly governed by hydrodynamical forces acting selectively on the gaseous component, rather than by gravitational interactions such as tidal stripping.

Note that no galaxies simultaneously satisfy the criteria for both gas inflow and ram pressure; however, galaxies affected by both gas outflow and ram pressure are counted as ram-pressure-dominated.

\section{Results} 
\label{sec:Results}
\subsection{Number ratios of starburst and quenching galaxies to normal star-forming galaxies}
\label{ssec:Number ratios of starburst and quenching galaxies to normal star-forming galaxies}
\begin{figure*}
    \centering
    \includegraphics[width=1.0\textwidth]{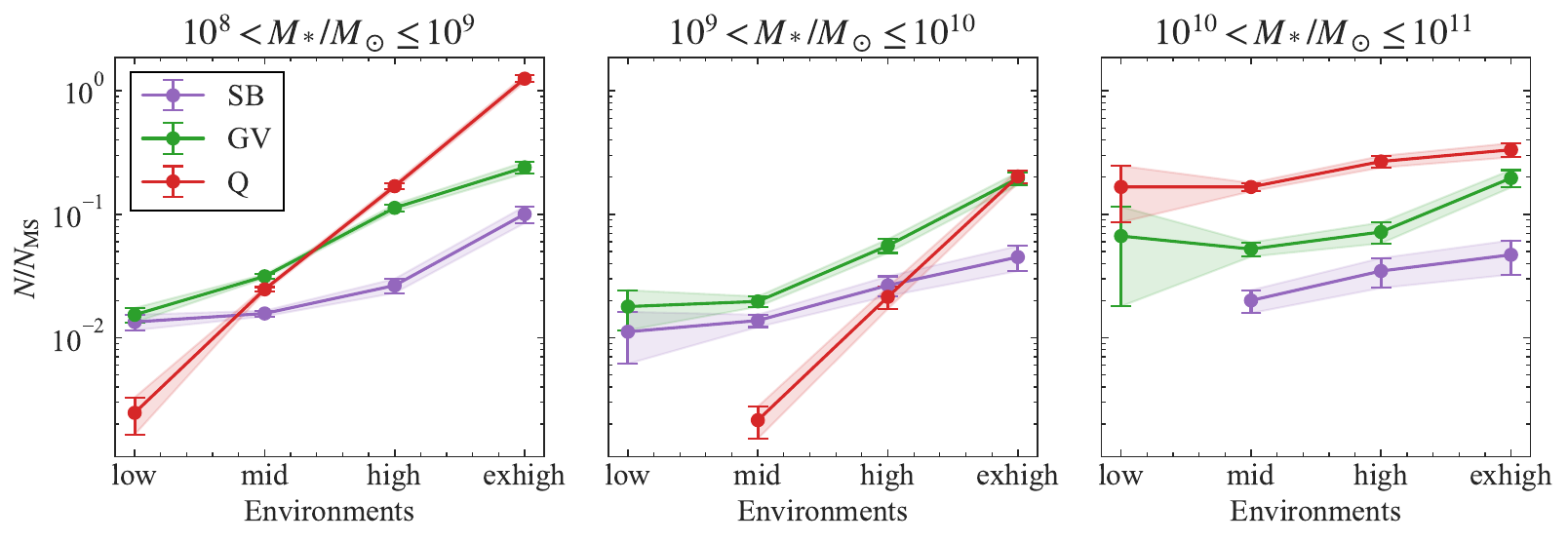}
    \caption{
    The number ratio of SB, GV and Q (plotted in purple, green and red lines) galaxies to normal MS galaxies as a function of environment. 
    Poisson errors are shown for each point.
    }
    \label{fig:fraction}
\end{figure*}
Figure~\ref{fig:fraction} shows the number ratio of SB, GV and Q galaxies to MS galaxies as a function of environment for each stellar mass range.
In the low- and intermediate-mass ranges, the number ratios of SB, GV and Q galaxies relative to MS galaxies increase towards higher-density environments.
For both SB and GV galaxies, the number ratios change significantly by around 1 dex between the low and ex-high environments.
Also, the upward trend of SB in low- and intermediate-mass regimes is consistent with the observational results in \cite{Daikuhara_2024_MNRAS}.
Galaxies in different environments follow the same star forming main sequence (consistent with ~\cite{Andrews_2025_AandA}, which investigated star formation activities in protocluster and field galaxies at $z=$0--4 using TNG100 and TNG300).
Instead of simply shifting the star-forming main sequence downward, the environment effects primarily acts to broaden its scatter, namely, environmental processes both promote and suppress star formation activities rather than merely shifting the main sequence up and down as a whole.
In contrast, for high-mass galaxies, these number ratios remain roughly constant regardless of the environment, despite a slight upward trend.
This is likely attributed to the deeper gravitational potential wells of more massive galaxies, which make them less susceptible to external environmental influences.

In the following section, we focus on low- and intermediate-mass galaxies, which show a clearer dependence on environment.

\subsection{Origin of starburst activities}
\label{ssec:Origin of starburst activities}
\begin{figure*}
    \centering
    \includegraphics[width=0.85\textwidth]{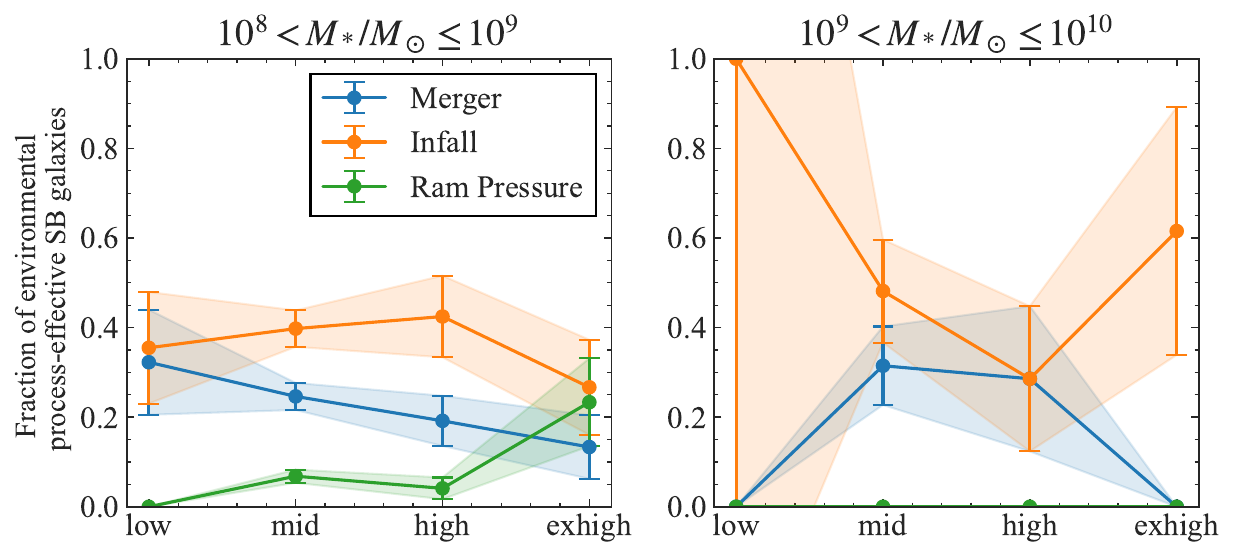}
    \caption{
    The fraction of SB galaxies for which each environmental process is effective, shown as a function of environment, and for each mass bin. 
    The blue, orange, and green lines represent the fractions of galaxies identified as major merger, gas inflow, and ram pressure, respectively. 
    Poisson errors are shown for each point.
    }
    \label{fig:SB}
\end{figure*}

Figure~\ref{fig:SB} represents the fraction of SB galaxies for which each environmental process is effective, shown as a function of environment.
The blue, orange, and green lines represent the fractions of galaxies identified as major merger, gas inflow, and ram pressure, respectively.
In high-density environment, particularly in the low- and intermediate-mass ranges, gas inflow and ram pressure are two dominant factors to trigger starburst events.
Conversely, merger-driven starbursts decrease in high-density environments. 
This may suggest that galaxies are already traveling too fast to actually merge together in the highest density cores \citep{Liu_2024_MNRAS}. 
In fact, the merger fraction in the low-mass regime decreases toward higher-density environments, indicating that this trend originates from a lower incidence of final merger events due probably to higher traveling velocity, although the chance of mere interactions is expected to be higher in high-density regions.
Instead, it is notable that a substantial fraction of low-mass SB galaxies in high-density environments are associated with strong effects of ram pressure.
This may indicate that the ram pressure temporarily compresses the gas within the galaxies and boost their star formation rates.
In the intermediate-mass bin, ram pressure-induced starbursts are absent across all the environments.

\subsection{Origin of environmental quenching}
\label{ssec:Origin of environmental quenching}
\begin{figure*}
    \centering
    \includegraphics[width=0.85\textwidth]{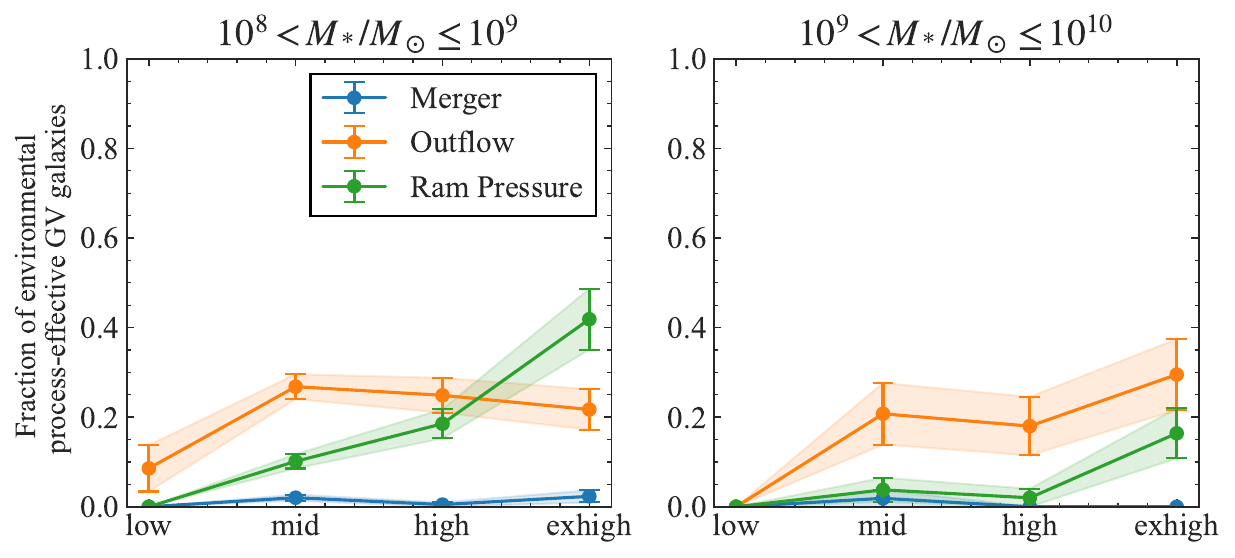}
    \caption{
    The fraction of GV galaxies for which each environmental process is effective, shown as a function of environment, and for each mass bin. 
    The blue, orange, and green lines represent the fractions of galaxies identified as major merger, gas outflow, and ram pressure, respectively. 
    Note that galaxies affected by both gas outflows and ram pressure are counted as ram pressure dominant galaxies and are excluded before identifying the gas outflow dominated galaxies. 
    Poisson errors are shown for each point.
    }
    \label{fig:GV}
\end{figure*}

Figure~\ref{fig:GV} represents the fraction of GV galaxies for which each environmental process is effective, shown as a function of environment.
The blue, orange, and green lines represent the fractions of galaxies identified as major merger, gas outflow, and ram pressure, respectively.
Note that galaxies affected by both gas outflows and ram pressure are counted as ram pressure dominant galaxies and are excluded before identifying the gas outflow-dominated galaxies.
We find a clear trend that the fraction of galaxies affected by ram pressure increases toward higher-density environments, particularly in the low-mass regime.
Combined with the results for SB galaxies, this suggests that ram pressure plays a dual role, both enhancing and suppressing star formation in low-mass galaxies.
Although non-RPS outflows account for approximately 20\% of the low- to intermediate-mass galaxies, their fraction remains roughly constant regardless of the environment, suggesting that they are more likely driven by supernova feedback associated with star formation. 
Furthermore, RPS contributes to quenching more significantly for low-mass galaxies compared to intermediate-mass counterparts. 
This mass dependence is likely due to the shallower gravitational potential of lower-mass galaxies, which reduces $P_{\mathrm{restore}}$ and makes their gas more vulnerable to stripping under a given strength of ram pressure.

\section{Discussion} 
\label{sec:Discussion}
\subsection{Time evolution of star forming activities}
\label{ssec:Time evolution of star forming activities}
To track the time sequence behaviors of galaxies currently exhibiting enhanced or suppressed star formation activities due to environmental effects at $z=2$, we trace their merger trees and determine the time variation of $\Delta\mathrm{MS}$.
Using all the simulated galaxies with $M_* > 10^8\,\mathrm{M_\odot}$ at each snapshot, we determine $\mathrm{SFR}_{\mathrm{MS}}$ following the same methodology described in \S \ref{sssec:Star formation activity}, and calculate the $\Delta\mathrm{MS}$ for the progenitors and descendants of the galaxies identified at $z=2$.

\begin{figure*}
    \centering
    \includegraphics[width=0.85\textwidth]{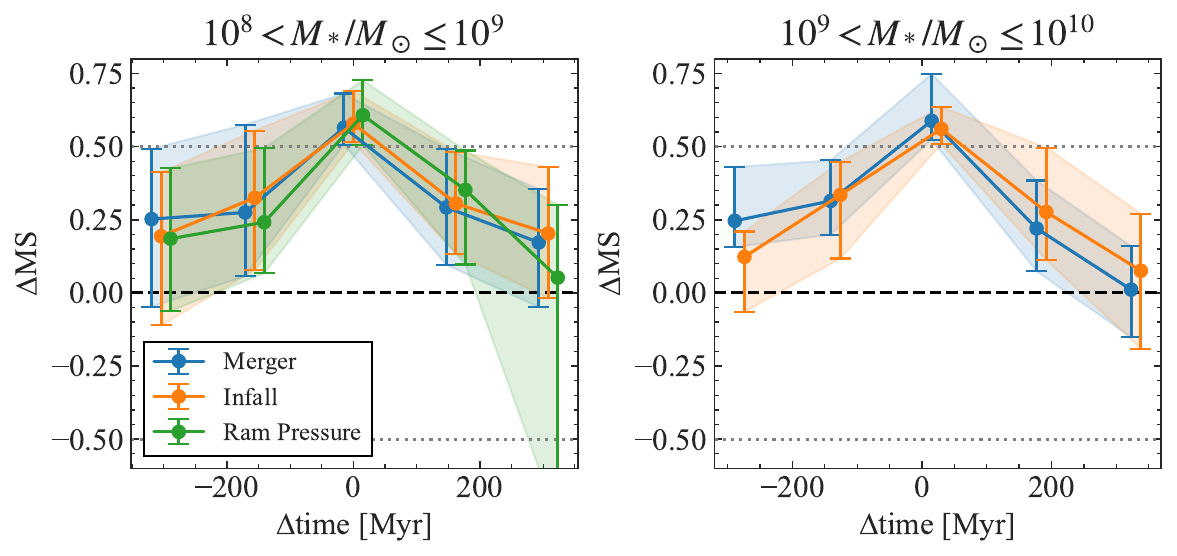}
    \caption{
    The time evolution of $\Delta\mathrm{MS}$ over the two preceding and succeeding snapshots for SB galaxies for which each environmental process is effective at $z=2$. 
    The blue, orange, and green lines represent the median values of $\Delta\mathrm{MS}$ of the galaxies identified as major merger, gas inflow, and ram pressure, respectively. 
    Bars represent the 16th--84th percentile intervals. 
    The horizontal dashed and dotted lines correspond to $\Delta\mathrm{MS} = 0$ and $\Delta\mathrm{MS} = \pm 0.5$.
    Points are slightly shifted along the horizontal axis to avoid overlapping error bars.
    }
    \label{fig:SBtime}
\end{figure*}

Figure~\ref{fig:SBtime} shows the time evolution of $\Delta\mathrm{MS}$ over the two preceding and succeeding snapshots for SB galaxies for which each environmental process is effective at $z=2$ and for each mass bin.
The blue, orange, and green lines represent galaxies identified as major merger, gas inflow, and ram pressure, respectively, and bars represent the 16th--84th percentile intervals.
Regardless of the stellar mass and environmental effects, SB galaxies temporarily move above the main sequence and subsequently return to the upper side of the main sequence.
These results are consistent with the scenario proposed by \cite{Tacchella_2016_MNRAS} in which galaxies evolve while oscillating around the star-forming main sequence.
The subsequent quenching following the major merger-driven starburst is not observed in the low- and intermediate-mass galaxies.
In the low-mass bin, conversely, our results suggest that a subset of galaxies experiencing a ram pressure-driven starburst is transitioning to quenching/quenched galaxies. 
Whether galaxies undergoing ram pressure-induced starburst can eventually return to the main sequence or continue to be quenched likely depends on whether the ram pressure is powerful enough to completely strip the gas reservoirs of galaxies.

\begin{figure*}
    \centering
    \includegraphics[width=0.85\textwidth]{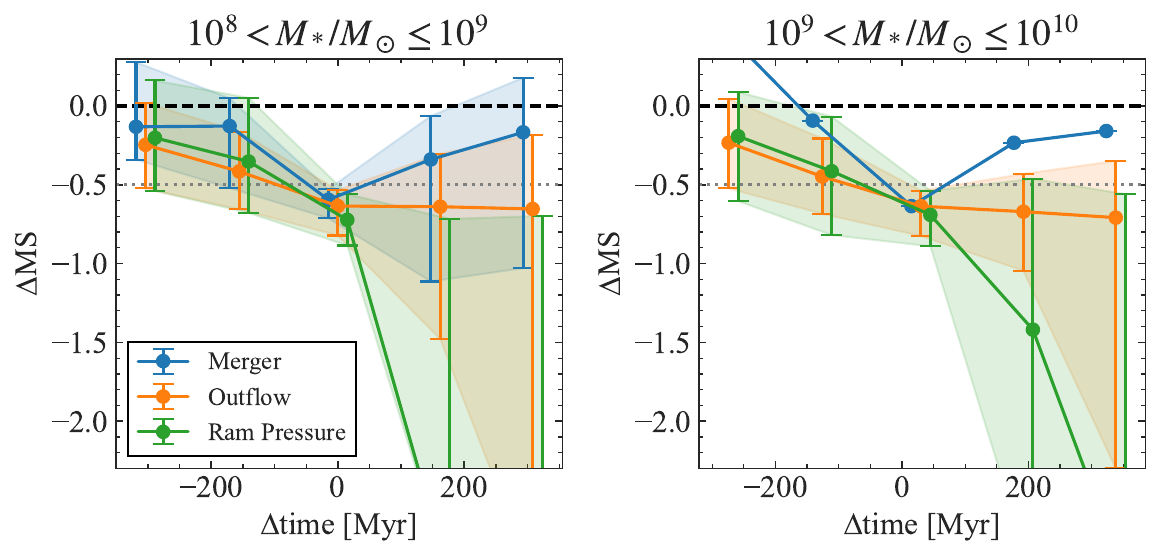}
    \caption{
    The time evolution of $\Delta\mathrm{MS}$ over the two preceding and succeeding snapshots for GV galaxies for which each environmental process is effective at $z=2$. 
    The blue, orange, and green lines represent the median values of $\Delta\mathrm{MS}$ of galaxies identified as major merger, gas outflow, and ram pressure, respectively. 
    The bars represent the 16th--84th percentile intervals. 
    The horizontal dashed and dotted lines correspond to $\Delta\mathrm{MS} = 0$ and $\Delta\mathrm{MS} = -0.5$.
    Points are slightly shifted along the horizontal axis to avoid overlapping error bars.
    }
    \label{fig:GVtime}
\end{figure*}

Figure~\ref{fig:GVtime} shows the time evolution of $\Delta\mathrm{MS}$ over the two preceding and succeeding snapshots for GV galaxies for which each environmental process is effective at $z=2$, and for each mass bin. 
The blue, orange, and green lines represent the median values of $\Delta\mathrm{MS}$ of galaxies identified as major merger, gas outflow, and ram pressure, respectively, and the bars represent the 16th--84th percentile intervals. 
Unlike the SB galaxies (Figure~\ref{fig:SBtime}), the time evolution of $\Delta\mathrm{MS}$ for the GV galaxies exhibits a clear difference depending on whether the galaxy is affected by ram pressure or other environmental effects. 
GV galaxies undergoing major mergers or gas outflows lead to suppressed star-formation activities after $z=2$ and stay below the main sequence. 
In contrast, the majority of GV galaxies experiencing ram pressure are transitioning rapidly to quenching/quenched galaxies. 
Such ram pressure-driven quenching is observed in both the low- and intermediate-mass bins, consistent with the trends seen in Figure~\ref{fig:GV}; however, the overall impact is significantly more pronounced in the low-mass regime. 
These results suggest that the sharp increase in the fraction of GV (and quiescent) galaxies in the higher-density environments is primarily driven by ram pressure stripping.

\subsection{Ram pressure driving starbursts and quenching}
\label{ssec:Ram pressure driving starbursts and quenching}
Recent observational studies have reported the existence of actual galaxies undergoing RPS at $z > 2$. 
For instance, \cite{Xu_2025_arXivastro-phGA} identified several RPS galaxies in a protocluster at $z = 2.51$ from the spatial offset of molecular gas distribution from the stellar component. 
Some of them exhibit suppressed star formation activities while others undergo starbursts. 
Furthermore, \cite{Li_2026_arXivastro-phGA} discovered a post-starburst RPS galaxy in a lensed group at $z = 3.06$.
From the simulation side, using a visually identified RPS galaxy sample in TNG50 \citep{Zinger_2023_MNRAS}, \cite{Rohr_2023_MNRAS} showed that most of the satellite galaxies after infall tend to lose cold gas by RPS.
In addition, \cite{Goller_2023_MNRAS} found that while ram pressure does not elevate the overall star formation activity, galaxies tend to undergo a brief compression-driven starburst during their first pericentric passage.

Our results are consistent with these previous studies where a certain fraction of ram pressure-effective galaxies are seen in the low-mass regime.
Ram pressure-effective SB galaxies exhibit lower gas fraction and higher star formation efficiency ($\mathrm{SFE} = \mathrm{SFR} / M_\mathrm{gas}$) compared to other environmental effects, although it is not yet statistically significant (see details in Appendix \ref{appendixC}).
This may indicate these starbursts are driven by gas compression (e.g., \cite{Bekki_2003_ApJ, Vulcani_2018_ApJL}).

To assess whether ram pressure affected galaxies are seen exclusively off the MS, we apply the same classifications to MS galaxies.
Other processes (mergers, gas inflows/outflows) affect $\sim 0.1$ of MS galaxies regardless of environment.
In contrast, the ram pressure-effective fraction among MS galaxies is negligible outside the exhigh environment, but rises to $\sim 0.2$ within it---comparable to that of the SB galaxies.
Therefore, experiencing ram pressure does not always drive a galaxy off the MS.
Indeed, hydrodynamic simulations \citep{Bekki_2013_MonNotRAstronSoc, Lee_2020_AstrophysJ, Zhu_2024_AstrophysJ} show that while ram pressure can both enhance and suppress star formation, affected galaxies can maintain star formation rates similar to those of isolated ones, depending on their orbital trajectories and infall stages.
Among the GV galaxies in the exhigh environment, the ram pressure-effective fraction reaches $\sim 0.4$, exceeding that of MS galaxies.
However, because our ram-pressure criterion depends on $M_\mathrm{gas}$ through its internal resistant pressure against the ram-pressure, relatively gas-poor GV galaxies can satisfy the criterion more easily. 
We note therefore that the excess of ram pressure-effective galaxies does not solely indicate the dominance of ram-pressure quenching.

Taken together, while ram pressure does not uniquely determine a galaxy's instantaneous star-forming state, our evolutionary tracking and pursuit of physical mechanisms indicate that it operates in a dual manner in extremely dense environments at $z = 2$, contributing to both star-formation enhancement and suppression.
Depending on the local gas density, orbital trajectory, infall stage, and galactic gravitational potential, ram pressure can have various effects: leaving star formation largely unaltered, or compressing the interstellar medium and triggering a brief starburst, or stripping the gas reservoir and accelerating quenching.

\subsection{Environmental effects on star formation activity at cosmic noon}
\label{ssec:Environmental effects on star formation activity at cosmic noon}
Recently, \citet{Hatamnia_2026_ApJ} analyzed the COSMOS-Web survey and found no significant correlation between local environment and star formation activity at $z \sim 2$, even after controlling for stellar mass.
This is consistent with our finding that the median star-forming main sequence ($\mathrm{SFR}_{\mathrm{MS}}$) does not shift with local overdensity, in agreement with wide-field observations \citep[e.g.,][]{Darvish_2016_ApJ}.
In our simulation, environmental effects appear primarily as a broadening of the scatter around the main sequence in denser regions.
Specifically, the number ratios of SB, GV, and Q galaxies to MS galaxies all increase toward higher-density environments.

This trend differs from that in the local Universe, where dense clusters predominantly suppress star formation \citep[e.g.,][]{Peng_2010_ApJ}.
In TNG100 at $z = 2$, overdense environments simultaneously increase the fractions of both starburst and quenching galaxies in the low- and intermediate-mass regimes.
By contrast, high-mass galaxies show little dependence on environment, likely due to their deeper gravitational potential wells.
At the low-mass end, the fractions of galaxies affected by gas inflow and ram pressure increase in dense environments.
These trends suggest that abundant gas inflow and temporary gas compression by ram pressure contribute to starbursts, whereas RPS drives rapid quenching.
Conversely, major-merger-driven starbursts become less frequent in the densest cores, likely because high relative velocities prevent galaxies from merging together \citep[e.g.,][]{Liu_2024_MNRAS}.
Previous IllustrisTNG studies at $z \sim 2$ reported an unchanged main sequence with higher merger fractions on protocluster scales \citep{Andrews_2025_AandA}, lower gas fractions in massive cluster progenitors \citep{Harshan_2021_ApJ}, and suppressed gas inflow onto massive satellites \citep{Harshan_2023_MNRAS}.
By tracing local density peaks with $\delta_5$ down to $M_* = 10^8\,\mathrm{M_\odot}$, our analysis extends these studies into the low-mass regime and indicates that hydrodynamical processes play a larger role than major mergers in high-density cores.

The simultaneous enhancement and suppression of star formation may help explain why observational studies at $z \sim 2$ report different environmental trends.
Some observations find enhanced star formation in low-mass protocluster galaxies \citep[e.g.,][]{Hayashi_2016_ApJL, Daikuhara_2024_MNRAS}, whereas others report environmental suppression or higher quiescent fractions \citep[e.g.,][]{Kawinwanichakij_2017_ApJ, Chartab_2020_ApJ}.
Other studies find no statistically significant correlation between local overdensity and specific star formation rate (sSFR = SFR/$M_*$) at fixed stellar mass \citep[e.g.,][]{Scoville_2013_ApJ, Darvish_2016_ApJ, Shi_2024_ApJ, Hatamnia_2026_ApJ}.
Observational studies at $z \sim 2$ report different environmental trends, which may reflect differences in sample selection, density definition, and stellar mass range.
The simultaneous enhancement and suppression of star formation seen in our simulation may help explain these apparently contradictory trends.
When promotion and suppression act on different galaxies depending on their infall stage and local gas density or on the same galaxies at different timescales, these opposite trends can partially cancel out in average quantities such as the median sSFR.
In addition, sample selection effects can influence the observed trends.
Narrow-band emission-line surveys are SFR-limited.
At $M_* \lesssim 10^9\,\mathrm{M_\odot}$, they preferentially detect galaxies on or above the main sequence while missing quiescent or heavily dust-obscured systems.
Relative to mass-selected samples, this selection bias can accentuate upward scatter from the field main sequence in dense regions.

Quantitative comparisons with individual protoclusters also require care regarding halo mass scales and evolutionary stages.
Because of its finite volume, TNG100 does not contain the rarest, most massive protoclusters whose $z = 0$ descendants exceed $M_{\mathrm{halo}} \gtrsim 10^{14.5}\,\mathrm{M_\odot}$.
Such extreme systems are often targeted by deep narrow-band imaging surveys \citep[e.g., ][]{Hayashi_2016_ApJL, Daikuhara_2024_MNRAS}.
Conversely, blank-field surveys mainly probe group- and filament-scale overdensities rather than the richest protocluster cores.
Even among massive protoclusters at $z \sim 2$, the balance between star formation enhancement and quenching likely depends on the dynamical and thermal state of the host halo.
Gas-rich, dynamically young systems favor gas inflow and low-mass starbursts, whereas more evolved systems with a hot, shock-heated intracluster medium \citep[e.g.,][]{DiMascolo_2023_Nature} are expected to experience stronger RPS-driven quenching.
Thus, our ex-high environment ($10^{12} \lesssim M_{\mathrm{halo}}/M_\odot \lesssim 10^{13.5}$ at $z = 2$; Figure~\ref{fig:env-halo}) mainly traces moderately massive protocluster cores rather than the most extreme cluster progenitors.

Finally, several modeling and analytical caveats should be noted when interpreting our simulation results.
In low-mass galaxies ($10^8 < M_*/\mathrm{M_\odot} < 10^9$), the quantitative threshold between ram-pressure compression and stripping depends on our model assumptions.
Specifically, it is sensitive to our spherically symmetric $\rho_{\mathrm{ICM}} \propto r^{-2}$ approximation, the baryonic mass resolution ($\sim 1.4 \times 10^6\,\mathrm{M_\odot}$), the effective equation-of-state ISM model that does not resolve cold molecular clouds \citep{Springel_2003_MNRAS}, and the feedback recipes \citep{Pillepich_2018a_MNRAS}.
Furthermore, our analysis relies on the simulation's snapshot spacing of $\sim 150\,\mathrm{Myr}$.
Due to this relatively coarse temporal resolution, physical phenomena occurring on shorter timescales such as short-lived starbursts, rapid transitions in star formation activity, or brief episodes of intense ram pressure, gas inflows, and outflows, may be missed or only partially captured.
These limitations make it difficult to predict the exact fractions of starburst and quiescent galaxies, and to directly compare the results with observations quantitatively.
Nevertheless, our qualitative result that gas processes broaden the scatter of the star-forming main sequence by simultaneously promoting and suppressing star formation in low-mass galaxies helps us understand the physical mechanisms of environmental effects in the early stage of cluster assembly and what we are actually seeing in the observed protoclusters at $z \sim 2$.

\section{Conclusions} 
\label{sec:Conclusions}
In this paper, we utilize TNG100 cosmological hydrodynamical simulation to investigate the environmental impact on star formation activities in galaxies.
We classify simulated galaxies by stellar mass, star formation activities and environment using the same indicators as in the observational studies.
To investigate the physical causes of the enhancement and suppression of star formation activities, we consider major mergers, gas flows, and ram pressure as external effects by tracing the time evolution of galaxies.
Our main findings are as follows:
\begin{enumerate}[label={(\roman*).}]
  \item We find a clear environmental trend that the number ratios of both starburst and quenching galaxies to normal star-forming galaxies significantly increase towards higher-density environments (Figure~\ref{fig:fraction}). 
  Environmental processes both promote and suppress star formation activities rather than merely shifting the star-forming main sequence up or down as a whole.
  
  \item In high-density environments, abundant gas inflow and ram pressure are the main drivers for triggering starbursts in low- to intermediate-mass galaxies, whereas merger-driven starbursts decline in dense environments (Figure~\ref{fig:SB}). 
  Remarkably, a substantial fraction of low-mass starbursts in dense environments are linked to strong ram pressure, suggesting that ram pressure temporarily compresses the internal gas of galaxies and boosts their star formation activities.
  
  \item The fraction of quenching galaxies affected by ram pressure increases toward higher-density environments, particularly at lower masses (Figure~\ref{fig:GV}). 
  Combined with the results for starburst galaxies, this underscores the dual roles of ram pressure for low-mass galaxies, namely simultaneously enhancing and suppressing their star formation activities.
  
  \item The time evolution of $\Delta\mathrm{MS}$ reveals that starburst galaxies temporarily rise above the main sequence before returning to its upper boundary. 
  Major merger-driven starbursts do not tend to result in the immediate quenching of low- and intermediate-mass galaxies.
  However, ram pressure-driven starbursts in low-mass galaxies tend to lead to quenching immediately after that (Figure~\ref{fig:SBtime}). 
  The quenching pathways seem to diverge by environmental effects. 
  Major mergers and gas outflows cause prolonged suppression below the main sequence, whereas ram pressure drives rapid quenching (Figure~\ref{fig:GVtime}). 
  Therefore, the sharp increase in the fractions of green valley and quiescent galaxies in dense environments is primarily driven by ram pressure stripping.
\end{enumerate}
Finally, as for the future prospects, deep and/or wide-field observations to be enabled by upcoming facilities such as Nancy Grace Roman space telescope, ULTIMATE-Subaru, ELT (Extremely Large Telescope), and TMT (Thirty Meter Telescope) will provide unprecedented observational constraints on early environmental impacts at cosmic noon, particularly for faint, low-mass galaxies, across various environments over large-scale structures.

\begin{acknowledgments}
HH is supported by Graduate Program on Physics for the Universe (GP-PU) at Tohoku University.
TK acknowledges financial support from JSPS KAKENHI Grant Numbers 24H00002 (Specially Promoted Research by T. Kodama et al.), 22K21349 (International Leading Research by S. Miyazaki et al.), and JSPS Core-to-Core Program (JPJSCCA20210003; M. Yoshida et al.).
HY is supported by MEXT/JSPS KAKENHI 26H02061 and JST FOREST Program, Grant Number JP-MJFR202Z.
KD acknowledges financial support from JSPS KAKENHI grant number 25K23411.
\end{acknowledgments}


\appendix

\section{Assumption of ICM profiles}
\label{appendixA}

\begin{figure}[t]
  \centering

  \begin{subfigure}{0.48\linewidth}
    \includegraphics[width=\linewidth]{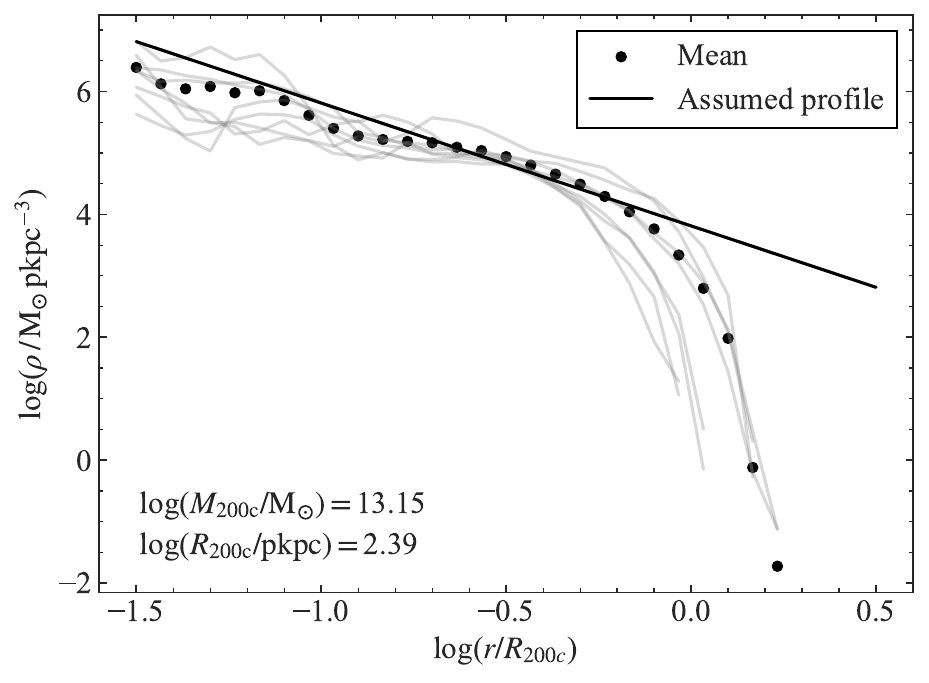}
  \end{subfigure}
  \hfill
  \begin{subfigure}{0.48\linewidth}
    \includegraphics[width=\linewidth]{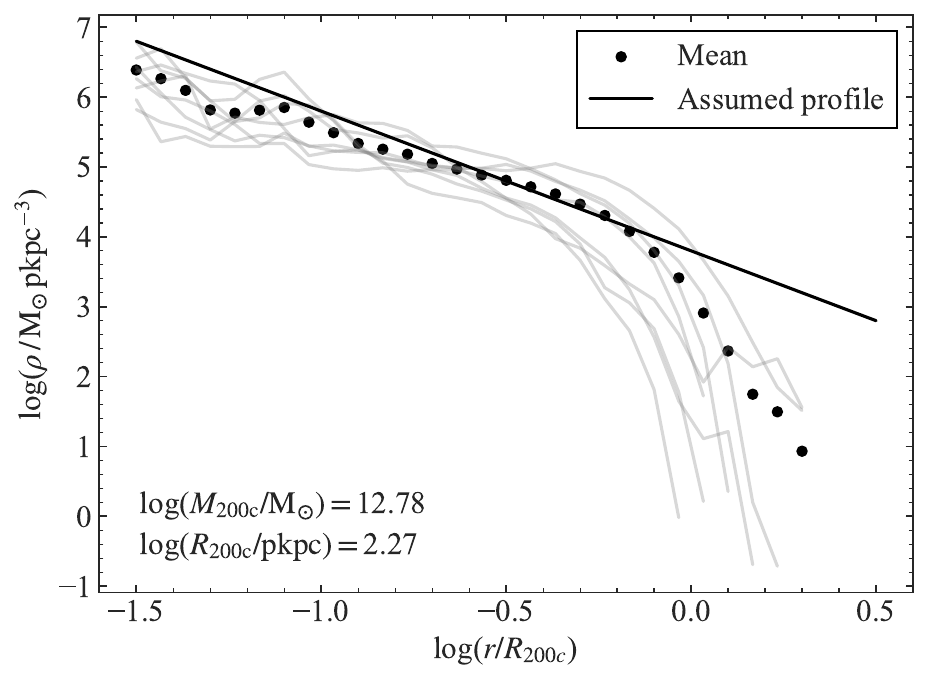}
  \end{subfigure}
  
  \begin{subfigure}{0.48\linewidth}
    \includegraphics[width=\linewidth]{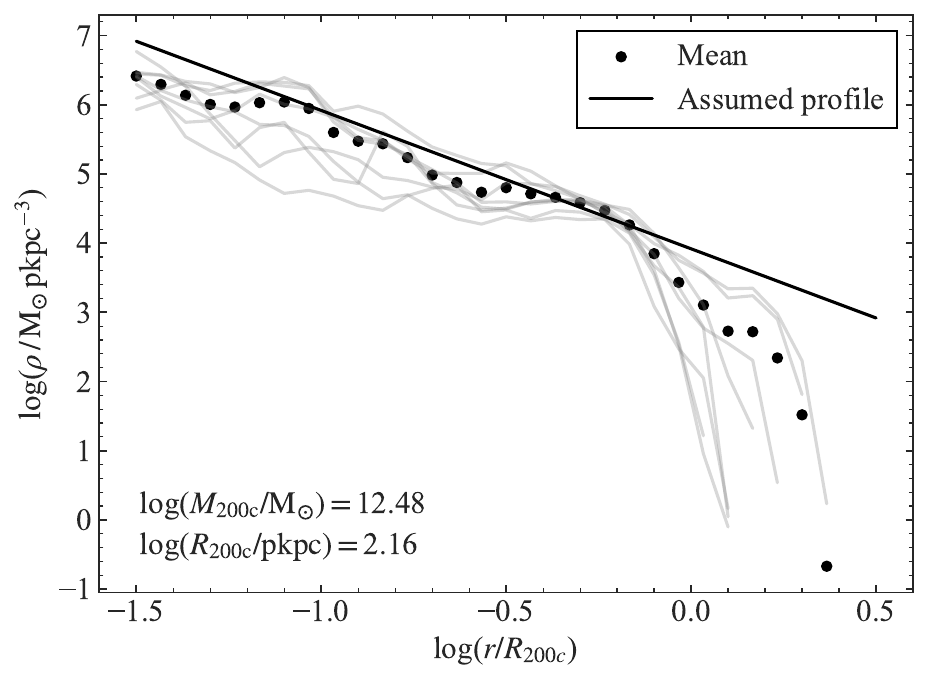}
  \end{subfigure}
  \hfill
  \begin{subfigure}{0.48\linewidth}
    \includegraphics[width=\linewidth]{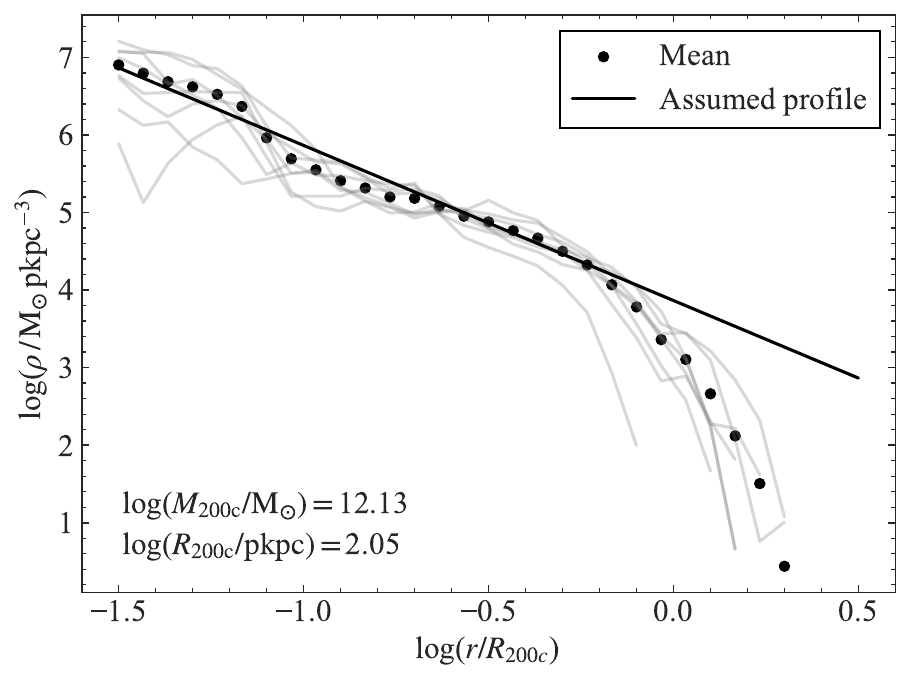}
  \end{subfigure}
  \caption{
  Four examples of ICM gas density profiles. 
  The black dots represent the mean ICM profile calculated directly from the gas particle distribution, while the gray lines show the individual profiles for each spatial octant. 
  The solid black line denotes the profile used in this work (Equation~\ref{eq:ICM}), derived under the assumption of a singular isothermal sphere.
  The halo mass ($M_{\mathrm{200c}}$) and radius ($R_{\mathrm{200c}}$) for each system are indicated in the bottom-left corner of the panel.
  }
  
  \label{fig:ICM}
\end{figure}

In this appendix, we evaluate our assumption on ICM gas density profiles.
Using the snapshot catalogs, we directly calculated the mean ICM density profile from the gas cell distribution. 
To account for spatial anisotropies in the ICM, we divided the volume centered on each halo along the $x$, $y$, and $z$ axes, calculating individual profiles for each of the eight octants as well.
Figure~\ref{fig:ICM} shows some examples of comparison among the mean ICM profile computed directly from the particle distribution (black dots), the individual profiles for each octant (gray lines), and the singular isothermal sphere profile derived from Equation~\eqref{eq:ICM} as assumed in this study (black line).
Although subtle variations are visible among the individual octants due to spatial anisotropy, our assumed profile shows remarkably good agreement with the mean profile within $r < R_{\mathrm{200c}}$, regardless of halo mass.

\section{Time evolution of gas fraction and star formation efficiency}
\label{appendixC}

\begin{figure}
    \centering
    \includegraphics[width=1.0\linewidth]{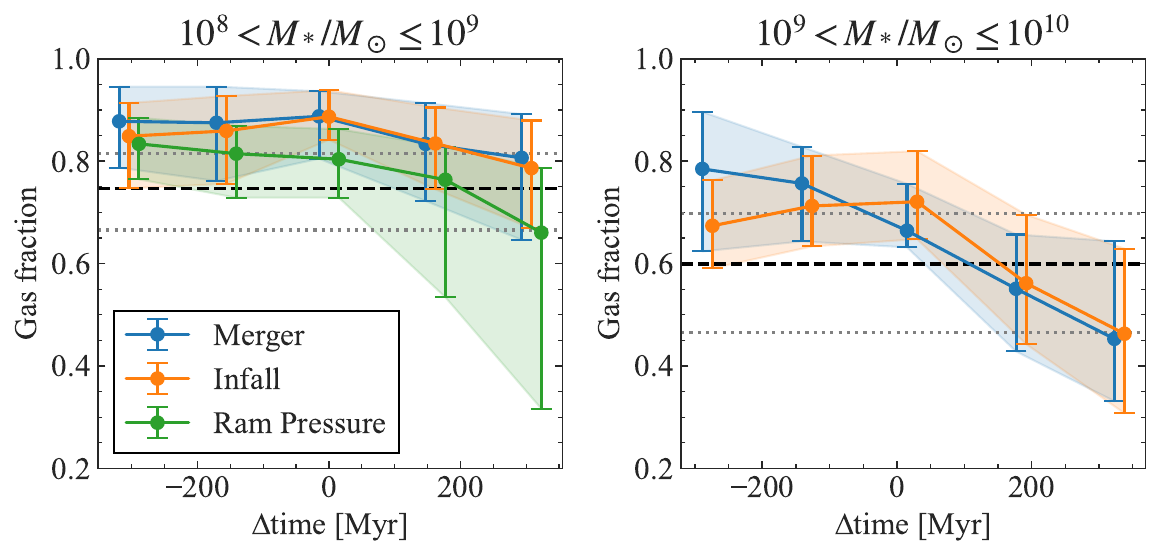}
    \caption{
    The time evolution of gas fraction over the two preceding and succeeding snapshots for SB galaxies for which each environmental process is effective at $z=2$. 
    The blue, orange, and green lines represent the median values of gas fraction of the galaxies identified as major merger, gas inflow, and ram pressure, respectively. 
    Bars represent the 16th--84th percentile intervals. 
    The horizontal dashed line represents the median gas fraction of MS galaxies unaffected by any environmental processes, while the dotted lines indicate the 16th and 84th percentiles.
    Points are slightly shifted along the horizontal axis to avoid overlapping error bars.
    }
    \label{fig:SB_fgas}
\end{figure}

\begin{figure}
    \centering
    \includegraphics[width=1.0\linewidth]{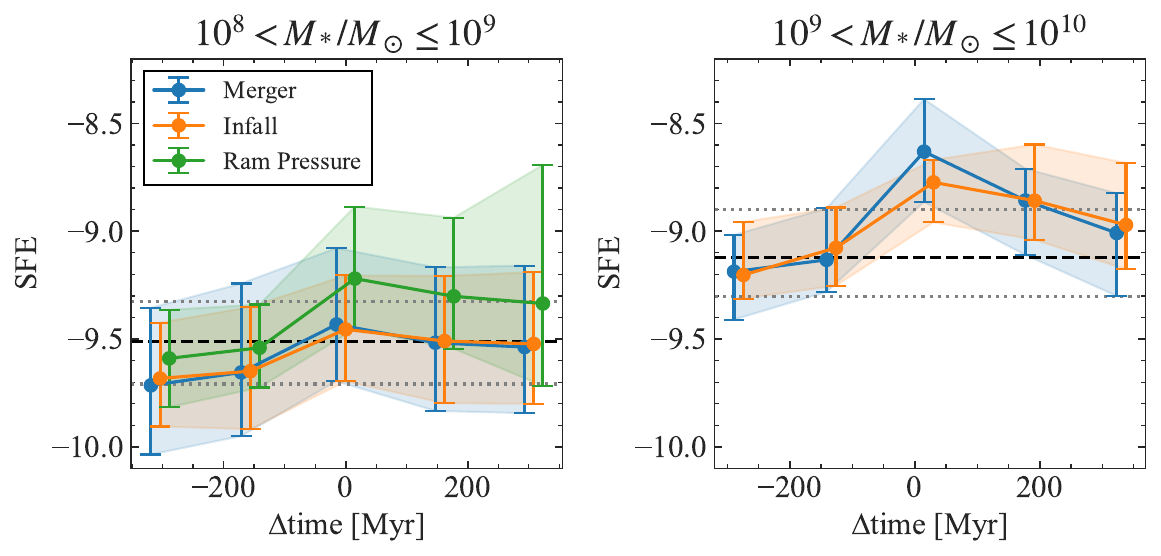}
    \caption{
    The time evolution of SFE over the two preceding and succeeding snapshots for SB galaxies for which each environmental process is effective at $z=2$. 
    The blue, orange, and green lines represent the median values of SFE of the galaxies identified as major merger, gas inflow, and ram pressure, respectively. 
    Bars represent the 16th--84th percentile intervals. 
    The horizontal dashed line represents the median SFE of MS galaxies unaffected by any environmental processes, while the dotted lines indicate the 16th and 84th percentiles.
    Points are slightly shifted along the horizontal axis to avoid overlapping error bars.
    }
    \label{fig:SB_SFE}
\end{figure}

Figure \ref{fig:SB_fgas} and Figure \ref{fig:SB_SFE} show the time evolution of gas fraction ($f_\mathrm{gas} = M_\mathrm{gas} / M_\mathrm{bar}$) and star formation efficiency ($\mathrm{SFE} = \mathrm{SFR} / M_\mathrm{gas}$) of SB galaxies at $z=2$.
Ram pressure-effective starburst galaxies tend to have lower gas fractions and higher SFEs than those driven by mergers or gas inflows, although these differences are not statistically significant.
These trends could reflect the gas compression induced by ram pressure. 
However, the elevated SFE is not necessarily an evidence for gas compression. 
Gas stripping that does not directly contribute to star formation can also lower $M_{\mathrm{gas}}$ and increase the SFE.
Furthermore, in the intermediate-mass regime at $z \le 2$, both mergers and gas inflows reduce the gas fraction below the mean values of MS galaxies.
The elevated SFE compensates for this lower gas fraction, keeping the galaxies on the star-forming main sequence (Figure~\ref{fig:SBtime}).


\bibliography{sample701}{}
\bibliographystyle{aasjournalv7}



\end{document}